\documentclass[preprintnumbers,article,amsmath,amssymb,floatfix,10pt,prd,superscriptaddress,nofootinbib,twocolumn]{revtex4}

\usepackage{doi}
\usepackage{hyperref}
\hypersetup{
  colorlinks=true,        
  linkcolor=magenta,         
  citecolor=red,         
}

\providecommand{\dif}{\mathrm{d}} \def\d{\dif}
\usepackage{graphicx}
\usepackage{dcolumn}
\usepackage{bm}
\usepackage{color}
\usepackage{enumitem}
\usepackage{amsmath}
\usepackage{amssymb}

\newcommand{\beq}{\begin{equation}}
\newcommand{\eeq}{\end{equation}}
\newcommand{\bea}{\begin{eqnarray}}
\newcommand{\eea}{\end{eqnarray}}

\usepackage{bbm}
\usepackage{amsfonts}
\usepackage{mathrsfs}
\usepackage{latexsym}
\usepackage{epsfig}
\usepackage{epstopdf}
\usepackage{epstopdf}
\usepackage{graphicx}
\usepackage{amssymb}
\usepackage{amsmath}
\usepackage{dcolumn}
\usepackage{bm}
\usepackage{color}
\usepackage{comment}
\usepackage{xcolor}
\usepackage{multirow}

\begin{document}
\title{Broken Integrability without Widespread Chaos in Massive Particles motion around a Kerr-Bertotti-Robinson Black Hole}

\author{Aiman Azhar}
\email{aimanazhar636@gmail.com }
\affiliation{Department of Physics, Zhejiang Normal University, Jinhua 321004, China}

\author{Shubham Kala}
\email{shubhamkala871@gmail.com}
\affiliation{Centre for Space Research, North-West University, Potchefstroom 2520,
South Africa}

\author{X. Gao}
\email{gaoxl@zjnu.edu.cn (Corresponding Author)}
\affiliation{Department of Physics, Zhejiang Normal University, Jinhua 321004, China}

\author{M. Yousaf}
\email{myousaf.math@gmail.com}
\affiliation{Department of Mathematics, Virtual University of Pakistan,\\ 54-Lawrence Road, Lahore 54000, Pakistan.}

\author{G. Mustafa}
\email{gmustafa3828@gmail.com }
\affiliation{Department of Physics, Zhejiang Normal University,
Jinhua 321004, China}

\begin{abstract}
We study the bound motion of neutral massive particles around a rotating Kerr-Bertotti-Robinson black hole, using recurrence quantification analysis, the largest Lyapunov exponent, the alignment indices SALI and GALI, Poincar\'e sections and a bifurcation analysis. In the Kerr limit the motion is integrable; a nonzero magnetic field breaks integrability through the conformal factor of the metric alone. Bound energies are delimited by a stable and an unstable equatorial circular orbit, born together in a saddle-centre bifurcation at the innermost stable circular orbit; the field raises the angular momentum of this fold and, unlike in the Kerr case, terminates the stable branch at an outer circular photon orbit. At a fixed relative energy, phase space remains dominated by invariant tori: the Lyapunov exponents of all swept orbits stay at the Kerr level, and SALI and GALI decay algebraically. Broken integrability appears instead as Birkhoff island chains surrounded by thin chaotic layers, and an orbit diagram against field strength reveals narrow chaotic windows at weak field. Determinism stays close to unity, the apparent field dependence of laminarity and trapping time is a sampling artefact, and only the longest diagonal line separates chaotic-layer orbits from their regular neighbours in most samplings. Since the Kerr-Bertotti-Robinson metric is an exact Einstein-Maxwell solution for a magnetised rotating black hole, these results indicate that orbital frequencies remain well defined for most bound orbits, supporting frequency-based modelling of extreme mass-ratio inspirals, and they establish conditions under which recurrence analysis can be trusted as a relativistic chaos diagnostic.\\

\end{abstract}

\maketitle

\date{\today}

\section{Introduction} \label{Sec1}

Black holes (BHs) provide a particularly important arena for exploring gravitational physics in strong field regime. The growing observational access to their immediate surroundings, especially through horizon scale imaging of M87* as well as Sgr~A*, has made it increasingly relevant to understand how geometry of a rotating BH interacts with physical environment around it \cite{psaltis2020gravitational,EventHorizonTelescope:2021bee,akiyama2019first,akiyama2022first,gralla2018observational}. In realistic astrophysical systems, motion of matter and radiation near a BH is influenced not only by gravity but also by surrounding electromagnetic fields, however such fields can alter orbital dynamics and are closely connected with accretion processes, relativistic outflows, and mechanisms of energy extraction \cite{blandford1977electromagnetic,gammie2003harm}. Understanding their effect on particle and photon trajectories is therefore an important ingredient in the study of rotating compact entities.

From a theoretical perspective, influence of electromagnetic fields on BH spacetimes can be investigated at different levels of approximation. Widely studied examples include externally imposed test fields, magnetized Kerr and Kerr-Newman configurations, and models incorporating nonlinear or quantum electrodynamic effects \cite{wald1974black,Karas:2014rka,Booth:2015nwa,junior2021shadows,wang2021kerr,Hu:2020usx,Junior:2021svb}. A conceptually different setting is provided by the Kerr-Bertotti-Robinson (KBR) solution, in which electromagnetic field is incorporated directly into an exact Einstein-Maxwell geometry \cite{KBR,Ovch25}. Rather than attempting to reproduce full complexity of an astrophysical plasma environment, this spacetime offers a comparatively clean framework in which the influence of a homogeneous electromagnetic background can be examined at the geometrical level. Its analytical structure is therefore particularly convenient for studying how rotation and electromagnetic effects modify orbital motion and onset of complex dynamical behavior~\cite{Zeng:2025olq,Zhou:2026tkm,Zhou:2026fvj,Zhang:2026myb,Wan:2026lca}.

The motion of test particles provides an effective way to study the geometrical and dynamical properties of a spacetime. In highly symmetric configurations, the equations of motion may be integrable. However, additional interactions or modifications of the background geometry can break integrability and lead to complex or chaotic trajectories. Chaos is characterized by a strong sensitivity to initial conditions and can significantly affect the long-term evolution and stability of particle orbits around compact objects~\cite{Dodelson:2025rng,Polchinski:2015cea}. The regular and chaotic dynamics of relativistic gravitational systems have been extensively investigated using orbital analysis, Lyapunov exponents, and phase-space techniques~\cite{Motter:2003jm,Wu:2003pe,Cornish:2003ig,Deich:2023oox,Jahnke:2019gxr,Singh:2024qfw,Pourkhodabakhshi:2025zpz,el2025chaotic,el2026stability,El-Nabulsi:2026pls}. Moreover, a broad class of BH inspired compact entities, including regular and ultracompact configurations, has been widely explored in GR and its extensions, with emphasis on stability, accretion, emission properties, strong-field effects, and observational signatures \cite{Takahashi2004Shapes,Kala:2024fvg,yousaf2024fuzzy,atamurotov2022black,asad2024evolution,yousaf2025dynamical,kala2026infrared,Singh:2026odr}.

Most existing studies of relativistic chaos rely on Lyapunov exponents or Poincare sections, which require long integration times and can be sensitive to the choice of reference trajectory or Poincare surface~\cite{Hu:2020usx,Junior:2021svb,Bamba:2010wfw,Aliev:2013jqz,singh2026probing,Singh:2026vfd,Kala:2026etg}. Recurrence quantification analysis (RQA) provides a complementary approach~\cite{eckmann1995recurrence,trulla1996recurrence,riley1999recurrence,zbilut2002recurrence,marwan2008historical}. Originally introduced by Eckmann et al.~through the recurrence plot~\cite{eckmann1995recurrence} and subsequently developed into a comprehensive set of quantitative measures by Marwan et al.~\cite{marwan2007recurrence}, RQA characterizes the regularity, determinism (DET), and intermittency of dynamical trajectories directly from their phase space recurrence structures. Unlike conventional perturbation based methods, RQA does not require stationarity, linearity, or a prior choice of a perturbed neighboring trajectory. This makes RQA particularly well suited to relativistic systems, where trajectories are often only available over finite affine parameter ranges and where extracting a reliable Lyapunov exponent can be numerically delicate. Its measures depend, however, on the sampling interval, the embedding and the recurrence threshold, which must be controlled before differences between orbits are attributed to the dynamics~\cite{marwan2007recurrence}. Despite its wide use in nonlinear dynamics, RQA remains comparatively underexplored as a diagnostic of chaotic photon motion around BHs, motivating its systematic application here~\cite{kopavcek2010recurrence}.

The study of particle dynamics and chaotic motion in the presence of external electromagnetic fields has attracted considerable attention in the context of BH physics. In particular, the interaction between charged particles and electromagnetic fields surrounding BHs provides a rich dynamical system in which regular and chaotic trajectories can arise from the coupling between gravitational and electromagnetic forces. Early investigations examined the motion of charged particles around weakly magnetized BHs and naked singularities, as well as the escape dynamics of charged particles in Ernst-type and Kerr spacetimes~\cite{AlZahrani:2014dfi,Babar:2015kaa,Huang:2015sra}. These studies demonstrated that external magnetic fields can significantly modify particle trajectories and introduce complex dynamical structures, including chaotic scattering and escape. The influence of BH rotation and frame dragging has also been investigated, revealing an intricate interplay between the magnetic field, spacetime rotation, and particle dynamics. In particular, studies of inclined and oblique magnetic fields showed that deviations from highly symmetric configurations can substantially enhance the complexity of particle motion~\cite{Karas:2014rka}. More recently, chaotic charged-particle dynamics have been explored in a variety of modified BH geometries, including regular, hairy, quantum-corrected, and near-horizon BH spacetimes, further demonstrating that the underlying spacetime geometry and electromagnetic environment play important roles in determining the transition between regular and chaotic motion~\cite{Cao:2024ihv,Khan:2023ikv,Hou:2023hto}. Recent works have extended this analysis to more complicated electromagnetic configurations, such as dyonic Kerr-Newman BHs immersed in Melvin-swirling universes and a Schwarzschild BH surrounded by swirling electromagnetic backgrounds~\cite{Cao:2025qpz,Li:2026zxk}. These developments motivate a systematic investigation of particle dynamics in BH spacetimes immersed in nontrivial electromagnetic environments, where the combined effects of gravity, electromagnetic interaction, and field structure may lead to new features in the phase-space dynamics and chaotic behavior.

Motivated by these considerations, in the present work we investigate the regular and chaotic dynamics of massive, electrically neutral test particles in the rotating KBR spacetime through RQA. The KBR geometry provides an exact Einstein-Maxwell background in which the influence of a homogeneous electromagnetic field is incorporated directly into the spacetime structure. Since its original derivation, this solution has been examined in various settings~\cite{Zeng25,Kumar25,Ali26,Wang:2025vsx,Zhang:2025ole,Mirkhaydarov:2026fyn,Roy:2026poj}. Unlike the Kerr-Melvin spacetime, which is of Petrov type I, the KBR metric is of type D and admits a conformal Killing-Yano 2-form~\cite{KBR,Gray:2025hidden}. As a consequence its null geodesics separate, whereas timelike geodesics are in general non-separable~\cite{Wang:2025vsx}. This makes the KBR spacetime a particularly clean setting for the question addressed here: in the Kerr limit $B=0$ the motion of a neutral massive particle is exactly integrable, and for $B\neq0$ the electromagnetic field breaks integrability through the geometry alone, without any direct coupling to the particle. We quantify how far this loss of integrability translates into chaotic motion, by constructing recurrence plots and evaluating the recurrence rate (RR), DET, laminarity (LAM), trapping time (TT), the longest diagonal line and the diagonal-line entropy, and we cross-check every RQA statement against the largest Lyapunov exponent (LLE), the smaller alignment index (SALI)~\cite{Skokos:2001sali}, the generalised alignment indices (GALI)~\cite{Skokos:2007gali} and Poincar\'e sections. Particular attention is paid to the dependence on the magnetic field parameter at fixed relative energy and on the initial position of the orbit, and to the robustness of the RQA trends against the sampling, recurrence-threshold and embedding choices.

The organization of this paper is as follows. In Sec.~\ref{Sec2}, we introduce the rotating KBR BH geometry and its horizon structure. In Sec.~\ref{sec:eom}, we formulate the Hamiltonian framework for timelike geodesics, discuss its integrability in the Kerr limit and its loss for $B\neq0$, and identify the region of bounded motion. In Sec.~\ref{sec:bifurcation}, we analyse the saddle-centre bifurcation of equatorial circular orbits that sets this region, and the orbit diagram of the off-equatorial motion against $B$. Sec.~\ref{Sec4} describes the numerical methods and presents Poincar\'e sections, Lyapunov exponents, the SALI and GALI indicators, recurrence plots and the RQA measures as functions of the magnetic field parameter and of the initial radius. In Sec.~\ref{sec:sensitivity}, we test the robustness of the RQA results against the numerical choices entering the analysis. The main findings are summarized in Sec.~\ref{sec:conclusion}.

\section{Rotating KBR BH} \label{Sec2}
The line element characterizing the geometry of the rotating KBR BH is given by \cite{KBR,Ovch25}
\bea\label{BH}
\d s^2 &=& \frac{1}{\chi} \left[-(dt - a \sin^2\theta d\phi)^2 \frac{Q}{\rho^2} + \frac{\rho^2}{Q}dr^2 + \frac{\rho^2}{P} d\theta^2\right. \nonumber \\ &+&\left. (a dt - (a^2 + r^2) d \phi)^2 \frac{P}{\rho^2} \sin^2\theta 
\right], 
\eea
in which the metric functions are expressed as
\begin{eqnarray*}
\Delta &=& a^2+r^2 \left(1-\frac{B^2 I_2 M^2 }{I_1^2} \right)-\frac{2 I_{2} M r}{ I_{1} },\\
\rho^2 &=& r^2 + a^2\, \cos^2\theta,\;\;
P = B^2 \cos^2\theta \left(\frac{I_2 M^2}{I_1^2}-a^2\right) + 1.\\
Q &=& ( 1 + B^2 r^2 ) \Delta,\;\;
\chi= \left(B^2 r^2+1\right)-B^2 \Delta \cos^2\theta\\
I_1 &=& 1-\frac{a^2 B^2}{2},\;\;\;
I_2 = 1 - a^2 B^2.
\end{eqnarray*}
Here, $M$ denotes the mass of the BH, $a$ is its rotation parameter, and $B$ characterizes the magnetic field. When $B=0$, the spacetime metric (\ref{BH}) reduces to the Kerr solution. The BH horizon can be obtained by solving the equation $\Delta=0$. For $M=1$ and $a=0.4$ the outer horizon lies at $r_+\simeq1.917$ for $B=0$ and moves out to $r_+\simeq1.959$ for $B=0.15$ (Table~\ref{tab:protocol}). We use the signature $(-,+,+,+)$ and units $G=c=M=1$, so that $B$ is measured in units of $1/M$. The bracket in Eq.~\eqref{BH} has the Carter form, with $Q$ a function of $r$ only and $P$ a function of $\theta$ only, multiplied by the conformal factor $1/\chi(r,\theta)$; this structure controls the integrability properties discussed in Sec.~\ref{sec:eom}.

\section{Equations of Motion: Hamiltonian Formalism}
\label{sec:eom}

The geodesic motion of a neutral test particle of rest mass $\mu$ in the spacetime of the rotating KBR BH is governed by the covariant Hamiltonian
\begin{equation}
    \mathcal{H} = \frac{1}{2}\,g^{\mu\nu}p_{\mu}p_{\nu} = -\frac{1}{2}\mu^2,
    \label{eq:hamiltonian}
\end{equation}
where $g^{\mu\nu}$ are the contravariant components of the KBR metric and $p_{\mu}$ are the covariant momenta conjugate to the coordinates $x^{\mu} = (t,\, r,\, \theta,\, \phi)$. We set $\mu=1$, so that $E$ and $L$ below are the energy and angular momentum per unit mass and the evolution parameter $\tau$ is the proper time. The stationarity and axial symmetry of the KBR spacetime yield two conserved quantities,
\begin{equation}
    E = -p_t, \qquad L = p_\phi,
    \label{eq:conserved}
\end{equation}
which reduce the dynamics to two degrees of freedom with the four-dimensional phase space $(r,\, \theta,\, p_r,\, p_\theta)$. Inverting the $(t,\phi)$ block of Eq.~\eqref{BH}, the Hamiltonian takes the compact form
\begin{eqnarray}
    g^{\mu\nu}p_\mu p_\nu &=& \frac{\chi}{\rho^2}\Big[\mathcal{R}(r,p_r)+\Theta(\theta,p_\theta)\Big], \label{eq:H_carter}\\
    \mathcal{R} &=& Q\,p_r^2-\frac{\big[(r^2+a^2)E-aL\big]^2}{Q}, \nonumber\\
    \Theta &=& P\,p_\theta^2+\frac{\big(L-aE\sin^2\theta\big)^2}{P\sin^2\theta}, \nonumber
\end{eqnarray}
so that, after multiplication by $2\rho^2/\chi$, the constraint \eqref{eq:hamiltonian} reads
\begin{equation}
    \mathcal{R}(r,p_r)+\Theta(\theta,p_\theta)+\frac{\rho^2}{\chi}=0 .
    \label{eq:constraint}
\end{equation}

\textit{\textbf{Kerr limit:}} For $B=0$ one has $\chi=1$, $P=1$ and $Q=\Delta$, and the last term, $\rho^2=r^2+a^2\cos^2\theta$, is a sum of a function of $r$ and a function of $\theta$. The Hamilton-Jacobi equation then separates and
\begin{equation}
    \mathcal{K}=\Theta+a^2\cos^2\theta=-\mathcal{R}-r^2
    \label{eq:carter}
\end{equation}
is conserved; it is related to the Carter constant $\mathcal{Q}_{\rm C}$ by $\mathcal{K}=\mathcal{Q}_{\rm C}+(L-aE)^2$. With the four integrals $\mathcal{H}$, $E$, $L$ and $\mathcal{K}$ in involution the motion is Liouville integrable, and every bounded orbit lies on an invariant torus.

\textit{\textbf{Magnetized case:}} For $B\neq0$ the term $\rho^2/\chi$ in Eq.~\eqref{eq:constraint} is no longer additively separable. Writing $x=\cos^2\theta$, one finds $\partial_x(\rho^2/\chi)=\big[a^2(1+B^2r^2)+B^2r^2\Delta\big]/\chi^2$, which depends on $x$ through $\chi$, so that $\partial_r\partial_x(\rho^2/\chi)\neq0$. The Hamilton-Jacobi equation does not separate, $\mathcal{K}$ is no longer conserved, and timelike geodesics are in general non-integrable~\cite{Wang:2025vsx}. The magnetic field therefore breaks the integrability of massive-particle motion through the geometry alone. We note that the same term is absent for $\mu=0$, so null geodesics of the KBR spacetime remain separable~\cite{Wang:2025vsx,Gray:2025hidden}: the loss of integrability studied here is specific to massive particles.

\textit{\textbf{Equatorial plane:}} All $\theta$-dependence of $\mathcal{H}$ enters through $\cos^2\theta$, so the plane $\theta=\pi/2$, $p_\theta=0$ is invariant. On it the motion has one degree of freedom and is integrable for every $B$. Chaos can only appear for orbits that leave the equatorial plane, and we therefore use the initial data
\begin{equation}
    r(0)=r_0,\quad \theta(0)=\frac{\pi}{2},\quad p_r(0)=0,\quad p_\theta(0)>0,
    \label{eq:ic}
\end{equation}
with $p_\theta(0)$ fixed by Eq.~\eqref{eq:hamiltonian}.

The canonical equations of motion are
\begin{eqnarray}
    \dot{r}        &=& \frac{\chi Q}{\rho^2}\,p_r, \qquad
    \dot{\theta}    =  \frac{\chi P}{\rho^2}\,p_\theta, \label{eq:xdot}\\[4pt]
    \dot{p}_r      &=& -\frac{\partial \mathcal{H}}{\partial r}, \qquad
    \dot{p}_\theta  =  -\frac{\partial \mathcal{H}}{\partial\theta}, \label{eq:pdot}
\end{eqnarray}
where an overdot denotes differentiation with respect to $\tau$; all derivatives are evaluated from closed-form expressions obtained by symbolic differentiation of Eq.~\eqref{eq:H_carter}.

\textit{\textbf{Bound motion and energy protocol:}} On the equator, Eq.~\eqref{eq:constraint} gives
\begin{eqnarray}
    Q\,p_r^2+P\,p_\theta^2 &=& \mathcal{F}(r), \label{eq:F}\\
    \mathcal{F}(r) &=& \frac{\big[(r^2+a^2)E-aL\big]^2}{Q} \nonumber\\
    && -(L-aE)^2-\frac{r^2}{1+B^2r^2}, \nonumber
\end{eqnarray}
so that motion through the equatorial plane is possible only where $\mathcal{F}>0$. Bounded motion requires an interval $[r_{\rm in},r_{\rm out}]$ with $\mathcal{F}>0$ that is separated from the horizon by a region with $\mathcal{F}<0$. We fix $M=1$, $a=0.4$ and $L=3.5$ throughout. For $L\le3$ no such interval exists for any $B$ considered, because the angular momentum of the prograde innermost stable circular orbit exceeds this value at all these field strengths (Sec.~\ref{sec:bifurcation}). At $L=3.5$ a bound interval exists for $E_{\min}(B)<E<E_{\max}(B)$, and this window moves to higher energies as $B$ grows, from $[0.9500,0.9915]$ at $B=0$ to $[1.0155,1.0180]$ at $B=0.15$ (Table~\ref{tab:protocol}). Energies above unity can therefore be bound for $B\neq0$, as expected from the Bertotti-Robinson asymptotics, in which $r^2/(1+B^2r^2)\to1/B^2$. Since no single energy keeps the orbits bound over the whole range of $B$, we compare orbits at a fixed relative position in the window,
\begin{equation}
    E(B)=E_{\min}(B)+0.9\,\big[E_{\max}(B)-E_{\min}(B)\big],
    \label{eq:Eprotocol}
\end{equation}
close to the upper edge, where the separatrix of the unstable orbits lies and chaotic motion is most likely. The bound interval at this energy shrinks from $[3.67,73.02]$ at $B=0$ to $[4.32,8.00]$ at $B=0.15$.

\begin{table}
\centering
\caption{Bound-energy window $[E_{\min},E_{\max}]$ for $L=3.5$, the energy $E=E_{\min}+0.9(E_{\max}-E_{\min})$ used for each $B$, the equatorial bound interval $[r_{\rm in},r_{\rm out}]$ at that energy, and the outer horizon $r_+$ ($M=1$, $a=0.4$).}
\label{tab:protocol}
\renewcommand{\arraystretch}{1.2}
\setlength{\tabcolsep}{3.5pt}
\begin{tabular}{ccccccc}
\hline
$B$ & $E_{\min}$ & $E_{\max}$ & $E$ & $r_{\rm in}$ & $r_{\rm out}$ & $r_+$ \\
\hline
0.00 & 0.9500 & 0.9915 & 0.9873 & 3.67 & 73.02 & 1.917 \\
0.03 & 0.9535 & 0.9925 & 0.9886 & 3.67 & 59.71 & 1.918 \\
0.05 & 0.9585 & 0.9940 & 0.9904 & 3.71 & 43.89 & 1.921 \\
0.07 & 0.9665 & 0.9965 & 0.9935 & 3.76 & 31.34 & 1.926 \\
0.10 & 0.9820 & 1.0025 & 1.0004 & 3.84 & 19.05 & 1.935 \\
0.12 & 0.9945 & 1.0075 & 1.0062 & 3.97 & 13.57 & 1.943 \\
0.15 & 1.0155 & 1.0180 & 1.0177 & 4.32 & 8.00 & 1.959 \\
\hline
\end{tabular}
\end{table}

\begin{table*}
\centering
\caption{Circular-orbit structure for $M=1$, $a=0.4$: outer horizon $r_+$, inner circular photon orbit $r_{\rm ph}$, radius, angular momentum and energy of the ISCO, outer circular photon orbit $r_{\rm LR}^{\rm out}$ (absent for $B=0$), and the unstable ($r_u$, $E_u$) and stable ($r_s$, $E_s$) circular orbits at $L=3.5$, whose energies bound the window of Table~\ref{tab:protocol}.}
\label{tab:isco}
\renewcommand{\arraystretch}{1.2}
\setlength{\tabcolsep}{6pt}
\begin{tabular}{ccccccccccc}
\hline
$B$ & $r_+$ & $r_{\rm ph}$ & $r_{\rm ISCO}$ & $L_{\rm ISCO}$ & $E_{\rm ISCO}$ & $r_{\rm LR}^{\rm out}$ & $r_u$ & $E_u$ & $r_s$ & $E_s$ \\
\hline
0.00 & 1.9165 & 2.4934 & 4.6143 & 3.0341 & 0.9249 & -- & 3.187 & 0.9919 & 9.03 & 0.9500 \\
0.05 & 1.9211 & 2.5095 & 4.6265 & 3.0681 & 0.9322 & 412.29 & 3.237 & 0.9944 & 8.68 & 0.9584 \\
0.10 & 1.9351 & 2.5603 & 4.6635 & 3.1780 & 0.9557 & 104.29 & 3.416 & 1.0026 & 7.67 & 0.9819 \\
0.15 & 1.9588 & 2.6536 & 4.7265 & 3.3919 & 1.0026 & 46.01 & 3.917 & 1.0183 & 6.02 & 1.0150 \\
\hline
\end{tabular}
\end{table*}
\section{Bifurcation analysis} \label{sec:bifurcation}

\subsection{Equatorial circular orbits}
\label{subsec:circ}

The bound-energy window of Table~\ref{tab:protocol} and the absence of bound motion for $L\le3$ are both set by the circular orbits in the equatorial plane. On the invariant plane $\theta=\pi/2$, $p_\theta=0$ the motion has one degree of freedom, with phase plane $(r,p_r)$ and $Q\,p_r^2=\mathcal{F}(r)$ from Eq.~\eqref{eq:F}. Its equilibria, $p_r=0$ and $\dot p_r=0$, are the circular orbits, which satisfy
\begin{equation}
    \mathcal{F}(r_c)=0,\qquad \mathcal{F}'(r_c)=0 ,
    \label{eq:circ}
\end{equation}
where a prime denotes $\partial_r$ at fixed $E$, $L$ and $B$. Equivalently, writing $\mathcal{F}=0$ as $E=V(r;L,B)$, with $V$ the effective potential (the larger root in $E$), circular orbits are the extrema of $V$. A circular orbit with $\mathcal{F}''(r_c)<0$, a minimum of $V$, is an isolated point of the allowed region $\mathcal{F}\ge0$ and a centre of the equatorial phase plane, stable against radial perturbations. One with $\mathcal{F}''(r_c)>0$, a maximum of $V$, is a saddle, whose separatrix divides bound orbits from orbits that plunge. Since $Q\mathcal{F}$ is a quadratic form in $(E,L)$, Eqs.~\eqref{eq:circ} can be solved exactly at each radius: with $L=uE$ they reduce to a quadratic equation for $u$, whose positive root gives the prograde orbit, and $E^2$ then follows from $\mathcal{F}=0$. We confirm the stability assignment independently from the linearisation of the full flow \eqref{eq:xdot}-\eqref{eq:pdot} about $(r_c,\pi/2,0,0)$, whose eigenvalues are $\pm i\omega_r$ and $\pm i\omega_\theta$, with $\omega_r^2$ and $\omega_\theta^2$ the squared radial and vertical epicyclic frequencies in proper time; $\omega_r^2<0$ signals a saddle. At every computed orbit the right-hand sides of Eqs.~\eqref{eq:xdot}-\eqref{eq:pdot} vanish to $2\times10^{-13}$ and $\mathcal{H}+1/2$ to $3\times10^{-13}$, and the sign of $\omega_r^2$ agrees with that of $-\mathcal{F}''$.

\begin{figure*}
	\centering
	\includegraphics[width=170mm,height=120mm]{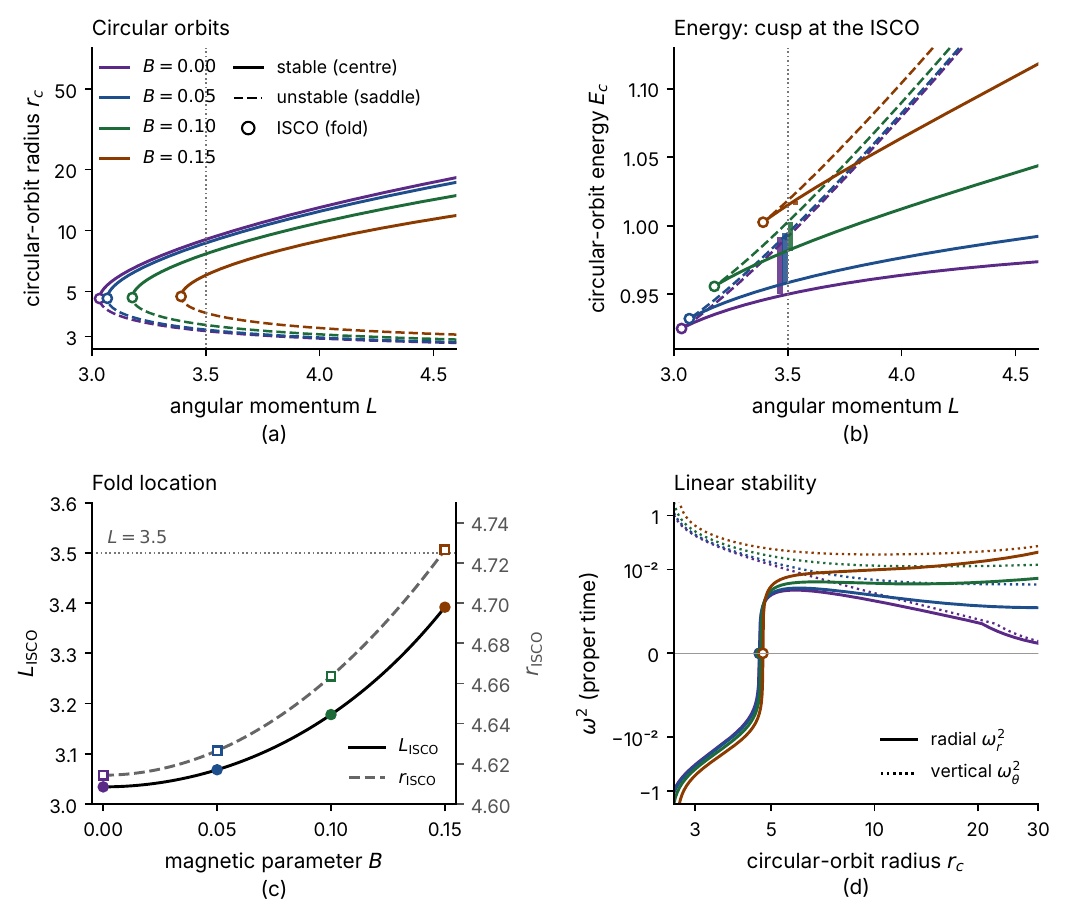}
	\caption{Saddle-centre bifurcation of prograde equatorial circular orbits for $B=0$, $0.05$, $0.10$ and $0.15$. (a) Radius of the circular orbits against $L$: stable branch (centres) solid, unstable branch (saddles) dashed, ISCO (fold) open circles; the dotted line marks $L=3.5$. (b) Energy of the circular orbits against $L$, with the cusp at the ISCO; the bars around $L=3.5$, drawn side by side for visibility, span the bound-energy window between the stable and unstable circular orbits at $L=3.5$. (c) $L_{\rm ISCO}$ (left axis, solid) and $r_{\rm ISCO}$ (right axis, dashed) against $B$ on a grid of step $0.0025$; markers show the four field strengths of (a). (d) Squared radial (solid) and vertical (dotted) epicyclic frequencies in proper time against the circular-orbit radius, on a symmetric logarithmic scale that is linear for $|\omega^2|<10^{-4}$; $\omega_r^2$ changes sign at the ISCO (open circles). $M=1$, $a=0.4$.}
	\label{fig:bif}
\end{figure*}

Figure~\ref{fig:bif}(a) shows the two branches for four field strengths. For $L>L_{\rm ISCO}(B)$ each angular momentum has one unstable circular orbit, at $r_u$, and one stable orbit, at $r_s>r_u$. The unstable branch begins at the inner circular photon orbit $r_{\rm ph}$, where $E$ and $L$ diverge, at $r_{\rm ph}=2.4934$ for $B=0$ and $2.6536$ for $B=0.15$. As $L$ decreases, the two branches approach each other and merge at the innermost stable circular orbit (ISCO), where in addition
\begin{equation}
    \mathcal{F}''(r_{\rm ISCO})=0 ,
    \label{eq:isco}
\end{equation}
and for $L<L_{\rm ISCO}$ no circular orbit exists. In dynamical-systems terms this is a saddle-centre bifurcation, the Hamiltonian counterpart of the saddle-node bifurcation, with $L$ as the control parameter. Near the fold, $\partial_rV\simeq\alpha\,(L-L_{\rm ISCO})+\beta\,(r-r_{\rm ISCO})^2$ with constants $\alpha$ and $\beta$, so that the two equilibria are separated by $r_s-r_u\propto(L-L_{\rm ISCO})^{1/2}$ and the radial eigenvalue pair passes through zero. Fitting $\ln(r_s-r_u)$ against $\ln(L-L_{\rm ISCO})$ for $10^{-7}\le L-L_{\rm ISCO}\le10^{-4}$ gives exponents between $0.500003$ and $0.500005$ at all four field strengths, and $\omega_r^2$ changes sign at $r_{\rm ISCO}$ [Fig.~\ref{fig:bif}(d)]. In the $(L,E)$ plane the two branches meet in a cusp [Fig.~\ref{fig:bif}(b)], the familiar picture of the ISCO as the point where the minimum and the maximum of the effective potential coalesce.

The fold moves with the magnetic field [Fig.~\ref{fig:bif}(c) and Table~\ref{tab:isco}]. Over $0\le B\le0.15$ the ISCO angular momentum rises from $L_{\rm ISCO}=3.0341$ to $3.3919$ and its energy from $0.9249$ to $1.0026$, while its radius moves out only from $4.6143$ to $4.7265$; all three increase monotonically on our grid of $61$ field values. In the Kerr limit the values reproduce the formula of Bardeen, Press and Teukolsky~\cite{Bardeen:1972fi} to within $10^{-14}$. For $B\neq0$ our $r_{\rm ISCO}$ agrees to $3\times10^{-14}$ with the closed form of Ref.~\cite{Wang:2025isco}, which is the Kerr formula with $M\to(r_++r_-)/2$ and $a^2\to r_+r_-$ and was inferred there by analogy with the Kerr case; our direct solution of Eqs.~\eqref{eq:circ} and \eqref{eq:isco} confirms it for this spin. As a further check, the same code with $a=0$ reproduces $r_{\rm ISCO}=6M/(1-B^2M^2)$ and the two circular photon orbits of the Schwarzschild-Bertotti-Robinson spacetime~\cite{Kutlu:2026sbr} to better than $10^{-10}$.

These results explain the choices of Sec.~\ref{sec:eom}. Bound motion at angular momentum $L$ requires $L>L_{\rm ISCO}(B)$, and since $L_{\rm ISCO}\ge3.034$ for all field strengths considered, no bound region exists for $L\le3$. At $L=3.5$ the bound-energy window is the gap between the energies of the stable and the unstable circular orbit, $E_s<E<E_u$: for all seven field strengths of Table~\ref{tab:protocol}, the values $E_{\min}$ and $E_{\max}$ found by scanning the energy agree with $E_s$ and $E_u$ to within the scan step of $5\times10^{-4}$. The window narrows as $B$ grows because $L_{\rm ISCO}$ approaches $L=3.5$: the margin $L-L_{\rm ISCO}$ falls from $0.47$ at $B=0$ to $0.11$ at $B=0.15$, and the window would close at the fold.

A difference from the Kerr case appears at large radii. For $B=0$ the stable branch extends to infinity, whereas for $B>0$ it ends at a finite radius, where $E$ and $L$ of the circular orbits diverge and the branch joins an outer circular photon orbit, at $r_{\rm LR}^{\rm out}=412.29$, $104.29$ and $46.01$ for $B=0.05$, $0.10$ and $0.15$ (Table~\ref{tab:isco}); it moves inward monotonically as $B$ grows. No second fold occurs before this radius, so all prograde circular orbits between the ISCO and the outer light ring are radially stable, and $\omega_\theta^2>0$ on all branches computed ($r_c\le200$), so that these orbits are vertically stable as well. For $a=0$ the outer light ring reduces to the outer, stable photon orbit of the Schwarzschild-Bertotti-Robinson spacetime~\cite{Kutlu:2026sbr}, with which our code agrees as stated above. The bound orbits studied in this paper lie well inside it: at $B=0.15$, for instance, the bound interval ends at $r_{\rm out}=8.00$, against $r_{\rm LR}^{\rm out}=46.01$.

\subsection{Orbit diagram}
\label{subsec:orbitdiagram}
\begin{figure*}
	\centering
	\includegraphics[width=170mm,height=120mm]{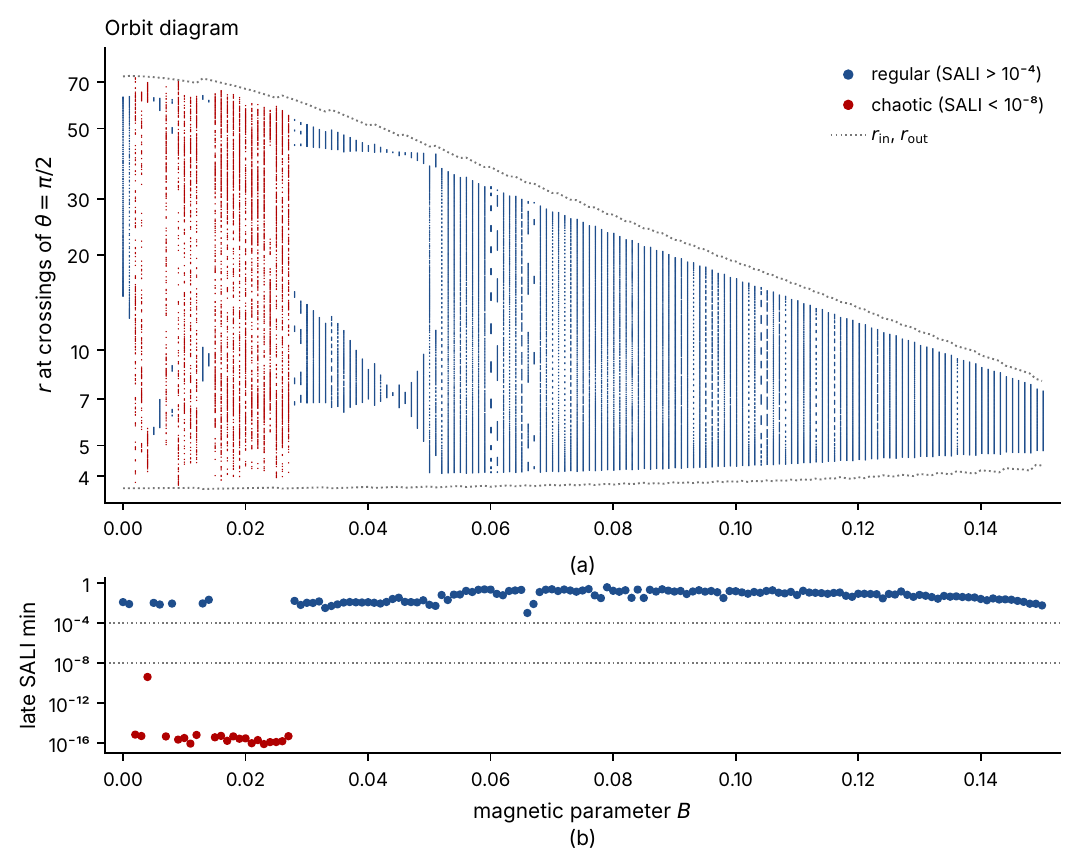}
	\caption{Orbit diagram of the sweep start against the field strength. (a) Radius at the upward crossings of the equatorial plane ($\theta=\pi/2$, $p_\theta>0$) for $151$ field strengths, $B=0$ - $0.15$ in steps of $0.001$, with $E$ from Eq.~\eqref{eq:Eprotocol} and $r(0)$ at $85\%$ of the bound interval. The first $400$ crossings of each orbit are shown, coloured by the SALI classification of the orbit (regular: minimum of SALI over the second half of the run above $10^{-4}$; chaotic: below $10^{-8}$). Dotted lines mark the edges $r_{\rm in}$ and $r_{\rm out}$ of the equatorial bound interval. (b) Minimum of SALI over the second half of each run; every orbit is integrated to $\tau\ge10^5$ and at least $200$ crossings. $M=1$, $a=0.4$, $L=3.5$.}
	\label{fig:orbitdiagram}
\end{figure*}

The fold of Sec.~\ref{subsec:circ} concerns the equatorial plane, on which the motion is integrable for every $B$. To follow the off-equatorial dynamics as the field changes, we construct the orbit diagram commonly used for this purpose. For each of $151$ field strengths, $B=0$ - $0.15$ in steps of $0.001$, we follow the orbit that starts at the sweep point of Sec.~\ref{Sec4}, with $E$ from Eq.~\eqref{eq:Eprotocol}, $r(0)$ at $85\%$ of the bound interval and the initial data \eqref{eq:ic}, and plot the radius at its upward crossings of the equatorial plane against $B$ [Fig.~\ref{fig:orbitdiagram}(a)]. Each orbit is integrated together with two deviation vectors to $\tau\ge10^5$ and at least $200$ crossings, and it is classified by the minimum of SALI (Sec.~\ref{subsec:methods}) over the second half of the run [Fig.~\ref{fig:orbitdiagram}(b)]. A regular orbit fills one or more narrow bands, the intersection of its invariant torus with the section, which deform smoothly with $B$; a chaotic orbit scatters its crossings over a wider range.

For $B\ge0.028$ all $123$ columns are regular, with SALI minima of at least $1.0\times10^{-3}$ and finite-time LLE estimates of $3.2\times10^{-5}$ - $7.7\times10^{-5}$ at the end of the run. The seven field strengths of the $B$ sweep all fall in regular columns, and for them the orbit diagram reproduces the SALI minima of Table~\ref{tab:RQA}. The weak-field end behaves differently. Between $B=0.002$ and $0.027$, $21$ of the $26$ columns are chaotic, in the windows $B=0.002$ - $0.004$, $0.007$, $0.009$ - $0.012$ and $0.015$ - $0.027$, with SALI minima of $8\times10^{-17}$ - $4\times10^{-10}$ and LLE estimates of $1.8\times10^{-4}$ - $1.2\times10^{-3}$. The columns at $B=0.005$, $0.006$, $0.008$, $0.013$ and $0.014$ between these windows are regular, as are those at $B=0$ and $0.001$. For the chaotic columns the bound interval extends to $r_{\rm out}=62$ - $73$, and their crossings range from $r=3.8$ to $72$, close to both edges of the bound interval. We checked the chaos at $B=0.022$ with the independent single-vector routine of Sec.~\ref{subsec:methods} at two integration tolerances ($10^{-10}$ and $10^{-12}$), which gives $\lambda(5\times10^4)=1.1\times10^{-3}$ and $9.8\times10^{-4}$ with log-log slopes of $0.06$ and $-0.06$, while $|\mathcal{H}+1/2|$ stays below $3\times10^{-12}$.

The orbit diagram therefore adds to the picture of the parameter sweeps. At the energy used throughout, the starting point of the sweeps lies on an invariant torus for every field strength from $B=0.028$ to $0.15$, but at the weakest fields, for which the bound orbits are largest, it is chaotic in narrow windows of $B$ that the seven-point sweep happens to miss.

\section{Numerical methods and results} \label{Sec4}

\subsection{Computational methodology}
\label{subsec:methods}
Hamilton's equations \eqref{eq:xdot}-\eqref{eq:pdot} are integrated with the eighth-order Dormand-Prince method (\texttt{DOP853}) with relative and absolute tolerances of $10^{-11}$ and $10^{-13}$. Along every orbit reported below $|\mathcal{H}+1/2|<1.1\times10^{-11}$, and for $B=0$ the Carter constant \eqref{eq:carter} is conserved to a relative accuracy of $1.4\times10^{-10}$, which validates both the equations and the integration.

Two sweeps are performed. In the first, $B\in\{0,0.03,0.05,0.07,0.10,0.12,0.15\}$ with $E(B)$ from Eq.~\eqref{eq:Eprotocol}, and each orbit starts, with the data \eqref{eq:ic}, at $r_0=r_{\rm in}+0.85\,(r_{\rm out}-r_{\rm in})$, a fixed relative position in the bound interval. In the second, $B=0.10$ and $r_0\in\{5,7,9,11,13,15\}$.

\textit{\textbf{Lyapunov exponents:}} The largest Lyapunov exponent (LLE) $\lambda$ is obtained from the variational equations integrated together with the orbit, the tangent vector being renormalised every $\Delta\tau=500$~\cite{Benettin:1980}. For a regular orbit the finite-time exponent decays roughly as $\tau^{-1}$ (up to a logarithm), whereas for a chaotic orbit it levels off at a positive value. We therefore report $\lambda$ at $\tau=10^5$ together with the slope of $\ln\lambda$ against $\ln\tau$: a slope near $-1$ indicates regular motion and a slope near $0$ chaotic motion.

\textit{\textbf{Alignment indices:}} As chaos indicators independent of the LLE we use the smaller alignment index (SALI)~\cite{Skokos:2001sali} and the generalised alignment indices GALI$_k$~\cite{Skokos:2007gali}. Four deviation vectors, initially orthonormal, are evolved with the variational equations, and each is normalised to unit length every $\Delta\tau=500$, keeping its direction. With $\hat{\mathbf{w}}_i$ the unit deviation vectors in the four-dimensional phase space $(r,\theta,p_r,p_\theta)$,
\begin{equation}
    \mathrm{SALI}=\min\left(\|\hat{\mathbf{w}}_1+\hat{\mathbf{w}}_2\|,\ \|\hat{\mathbf{w}}_1-\hat{\mathbf{w}}_2\|\right),
    \label{eq:SALI}
\end{equation}
and GALI$_k$ is the volume of the parallelepiped spanned by $\hat{\mathbf{w}}_1,\dots,\hat{\mathbf{w}}_k$, computed as the product of the singular values of the $4\times k$ matrix whose columns are these vectors~\cite{Skokos:2007gali}. For a chaotic orbit all deviation vectors align with the most unstable direction, and for a system with two degrees of freedom SALI and GALI$_2$ decrease as $e^{-\lambda\tau}$, GALI$_3$ as $e^{-2\lambda\tau}$ and GALI$_4$ as $e^{-4\lambda\tau}$. For a regular orbit on a two-dimensional torus, SALI and GALI$_2$ fluctuate around nonzero values, while GALI$_3\propto\tau^{-2}$ and GALI$_4\propto\tau^{-4}$~\cite{Skokos:2007gali}. We classify an orbit as chaotic when the minimum of SALI over the second half of the run is below $10^{-8}$ and as regular when it is above $10^{-4}$, and leave intermediate cases undecided; these thresholds are our choice. The implementation reproduces the expected behaviour for the H\'enon-Heiles system~\cite{Henon:1964} at energy $1/8$ (normalisation every $\Delta t=10$): for the regular orbit started at $(x,y,p_y)=(0,0.1,0)$, GALI$_2$, GALI$_3$ and GALI$_4$ have log-log slopes $-0.02$, $-1.99$ and $-4.01$ over $10^3\le t\le10^4$, and for the chaotic orbit started at $(0,-0.25,0)$ SALI drops below $10^{-8}$ at $t=520$.

\textit{\textbf{Poincar\'e sections:}} Sections are taken at upward crossings of the equatorial plane, $\theta=\pi/2$ with $p_\theta>0$, and plotted in the $(r,p_r)$ plane. For each $B$ shown, ten orbits start at $5\%$ - $95\%$ of the bound interval on the same energy surface.

\textit{\textbf{Recurrence analysis.:}} The recurrence matrix is
\begin{equation}
    R_{ij} = \Theta\!\left(\varepsilon - \left\|\mathbf{X}_i -
    \mathbf{X}_j\right\|\right), \quad i,j = 1, 2, \ldots, N,
    \label{eq:recurrence_matrix}
\end{equation}
where $\mathbf{X}_i=(r_i,\theta_i,p_{r,i},p_{\theta,i})$ is the full state at the $i$-th sample, each component standardised to zero mean and unit variance, $\|\cdot\|$ is the Euclidean norm and $\Theta$ the Heaviside function~\cite{eckmann1995recurrence,marwan2007recurrence}. Using the full state avoids the false recurrences of a two-dimensional projection. Each orbit is sampled at $N=2000$ points with a fixed step $\Delta\tau=4$. The radial periods in the two sweeps range from $81.5$ ($B=0.15$) to $1579$ ($B=0$), so every orbit has at least $20$ samples per radial period. The threshold $\varepsilon$ is chosen for each orbit so that the recurrence rate,
\begin{equation}
    \mathrm{RR} = \frac{1}{N_{\rm p}} \sum_{|i-j|\geq w} R_{ij},
    \label{eq:RR}
\end{equation}
equals $5\%$, where the sum excludes a Theiler window $w=5$ around the main diagonal~\cite{Theiler:1986} and $N_{\rm p}$ is the number of pairs outside it. A fixed RR makes the other measures comparable between orbits. From the distributions $P(l)$ of diagonal and $P(v)$ of vertical line lengths we compute
\begin{eqnarray}
    \mathrm{DET} &=& \frac{\sum_{l \geq l_{\min}} l\, P(l)}{\sum_{l \geq 1} l\, P(l)}, \label{eq:DET}\\
    \mathrm{LAM} &=& \frac{\sum_{v \geq v_{\min}} v\, P(v)}{\sum_{v \geq 1} v\, P(v)}, \label{eq:LAM}\\
    \mathrm{TT} &=& \frac{\sum_{v \geq v_{\min}} v\, P(v)}{\sum_{v \geq v_{\min}} P(v)}, \label{eq:TT}\\
    \mathrm{ENTR} &=& -\sum_{l\geq l_{\min}} p(l)\ln p(l), \label{eq:ENTR}
\end{eqnarray}
with $l_{\min}=v_{\min}=2$ and $p(l)$ the normalised distribution of diagonal lines with $l\ge l_{\min}$, together with the longest diagonal line $L_{\max}$~\cite{marwan2007recurrence}. DET measures the fraction of recurrences on diagonal lines, i.e.\ trajectory segments that stay close for several steps; LAM and TT measure the fraction of recurrences on vertical lines and their mean length, which reflect slow passages through a region of phase space; ENTR measures the diversity of diagonal-line lengths. $L_{\max}$ is related to the time over which nearby segments stay together and hence, for a chaotic orbit, to the inverse of $\lambda$. TT is undefined when no vertical line exists, and otherwise $\mathrm{TT}\ge v_{\min}$.

\begin{figure*}
	\centering
	\includegraphics[width=\textwidth]{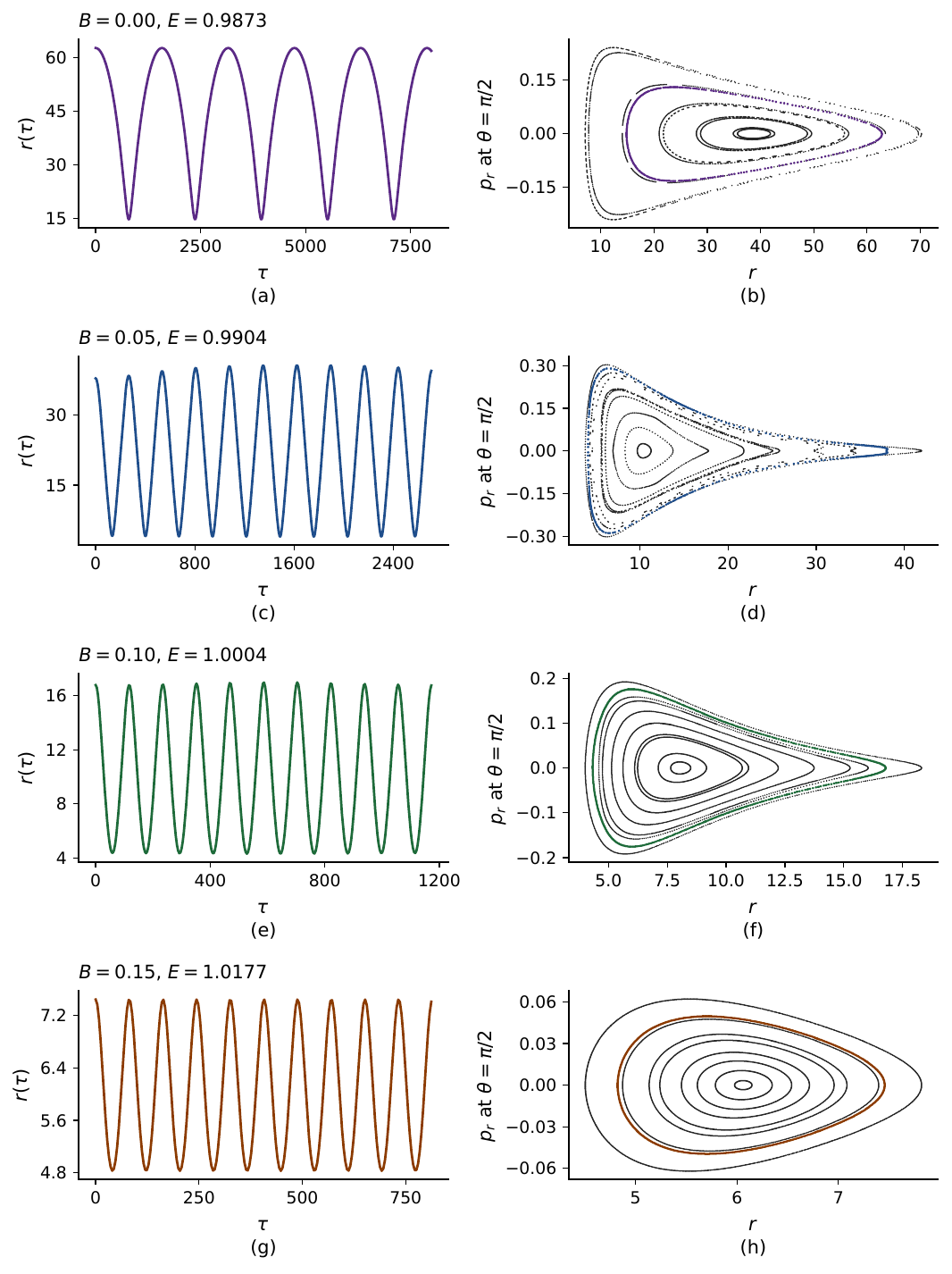}
	\caption{Orbits of the $B$ sweep for $B=0$ [(a), (b)], $0.05$ [(c), (d)], $0.10$ [(e), (f)] and $0.15$ [(g), (h)], with $E$ from Eq.~\eqref{eq:Eprotocol}. Left column: radial coordinate $r(\tau)$ over ten radial periods (five for $B=0$). Right column: Poincar\'e sections at $\theta=\pi/2$, $p_\theta>0$ for ten orbits on the same energy surface (dark points), with the sweep orbit in the colour of its left panel; integration to $\tau=3\times10^4$ ($4\times10^5$ for $B=0$). $M=1$, $a=0.4$, $L=3.5$.}
	\label{fig:orbits}
\end{figure*}

\subsection{Orbits and Poincar\'e sections}
\label{subsec:sections}
Fig.~\ref{fig:orbits} shows the radial motion and the Poincar\'e sections for four field strengths. As $B$ grows the bound region contracts and the radial period shortens, from $1579$ at $B=0$ to $81.5$ at $B=0.15$, while the radial oscillation remains regular. At $B=0$ the sections consist of smooth nested curves, as required by the conserved Carter constant. For $B=0.05$, $0.10$ and $0.15$ the sections still consist of closed invariant curves surrounding a central fixed point; no scattered region is visible at this resolution. The orbits of the $B$ sweep with $B>0$ stay close to the equatorial plane, with $|\theta-\pi/2|\le0.28$, while the $B=0$ orbit reaches $|\theta-\pi/2|=0.84$.

\begin{figure*}
	\centering
	\includegraphics[width=170mm,height=70mm]{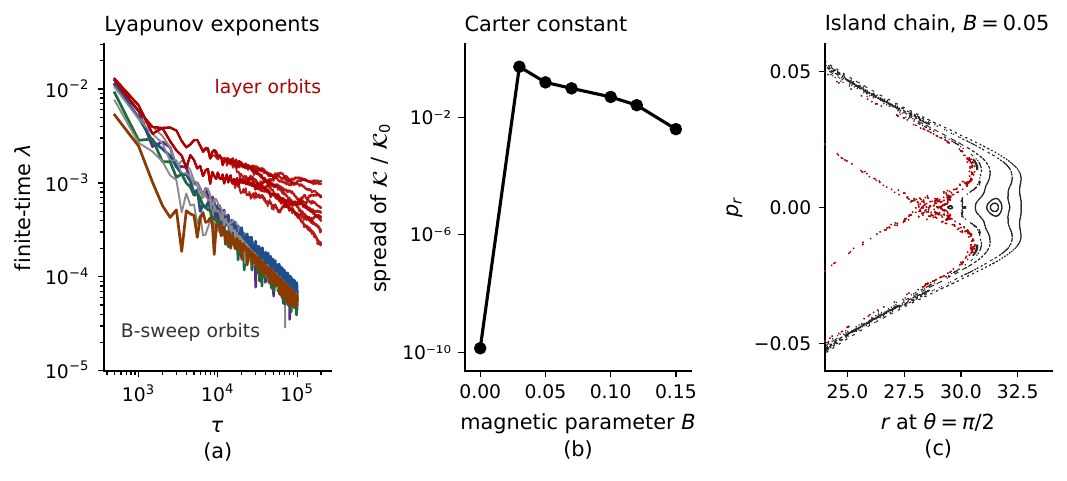}
	\caption{(a) Finite-time LLE for the seven orbits of the $B$ sweep (coloured for $B=0$, $0.05$, $0.10$, $0.15$, grey otherwise) and for ten starts near the chaotic layer at $B=0.05$, $r(0)=28.6$ and $29.1$ each offset by $0$, $\pm10^{-9}$ and $\pm10^{-6}$ (red). (b) Relative spread of the Carter-like quantity $\mathcal{K}=\Theta+a^2\cos^2\theta$ along the orbits of the $B$ sweep over $\tau\le7996$. (c) Enlarged Poincar\'e section at $B=0.05$ for nine orbits with $r(0)=28.6$ - $32.6$, showing a Birkhoff island chain; the two orbits with a positive Lyapunov exponent ($r(0)=28.6$ and $29.1$) are shown in red.}
	\label{fig:lyap}
\end{figure*}

\begin{figure*}
	\centering
	\includegraphics[width=170mm,height=70mm]{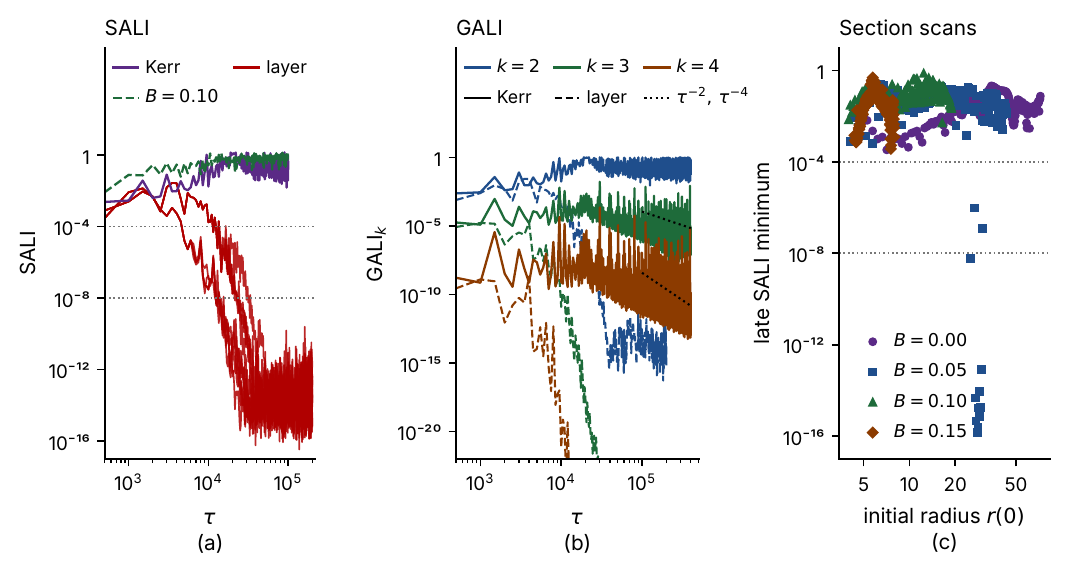}
	\caption{Alignment indices. (a) SALI against proper time for the Kerr orbit and the $B=0.10$ orbit of the $B$ sweep and for the ten starts in the chaotic layer at $B=0.05$ (offsets as in Fig.~\ref{fig:lyap}). (b) GALI$_2$, GALI$_3$ and GALI$_4$ for the Kerr orbit of the $B$ sweep continued to $\tau=4\times10^5$ (solid) and for the layer orbit with $r(0)=29.1$ (dashed); dotted lines show the asymptotic laws $\tau^{-2}$ and $\tau^{-4}$ of GALI$_3$ and GALI$_4$ for a regular orbit, drawn from $\tau=10^5$ and offset upward for clarity. (c) Minimum of SALI over $5\times10^4\le\tau\le10^5$ for $150$ starts with $p_r=0$ spread over $1\%$ - $99\%$ of the bound interval, for $B=0$, $0.05$, $0.10$ and $0.15$. Dotted horizontal lines in (a) and (c) mark the thresholds $10^{-4}$ and $10^{-8}$. $M=1$, $a=0.4$, $L=3.5$, $E$ from Eq.~\eqref{eq:Eprotocol}.}
	\label{fig:sali}
\end{figure*}

\begin{figure*}
	\centering
	\includegraphics[width=170mm,height=100mm]{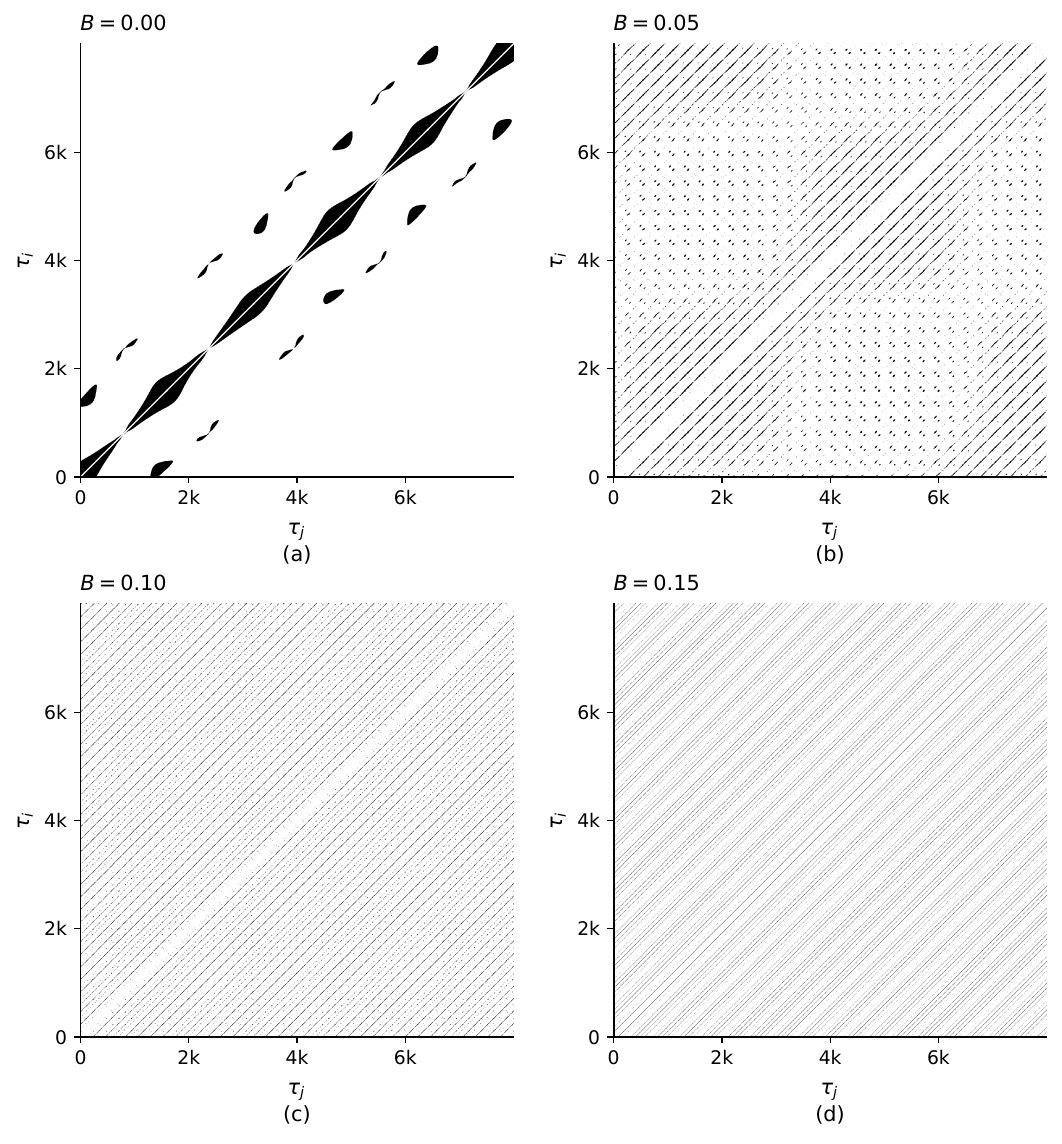}
	\caption{Recurrence plots of the orbits of the $B$ sweep for $B=0$, $0.05$, $0.10$ and $0.15$, built from the standardised state $(r,\theta,p_r,p_\theta)$ sampled at $\Delta\tau=4$ ($N=2000$), with the threshold set for $\mathrm{RR}=5\%$ outside a Theiler window of 5 samples.}
	\label{fig:rpB}
\end{figure*}
\begin{figure*}
	\centering
	\includegraphics[width=170mm,height=100mm]{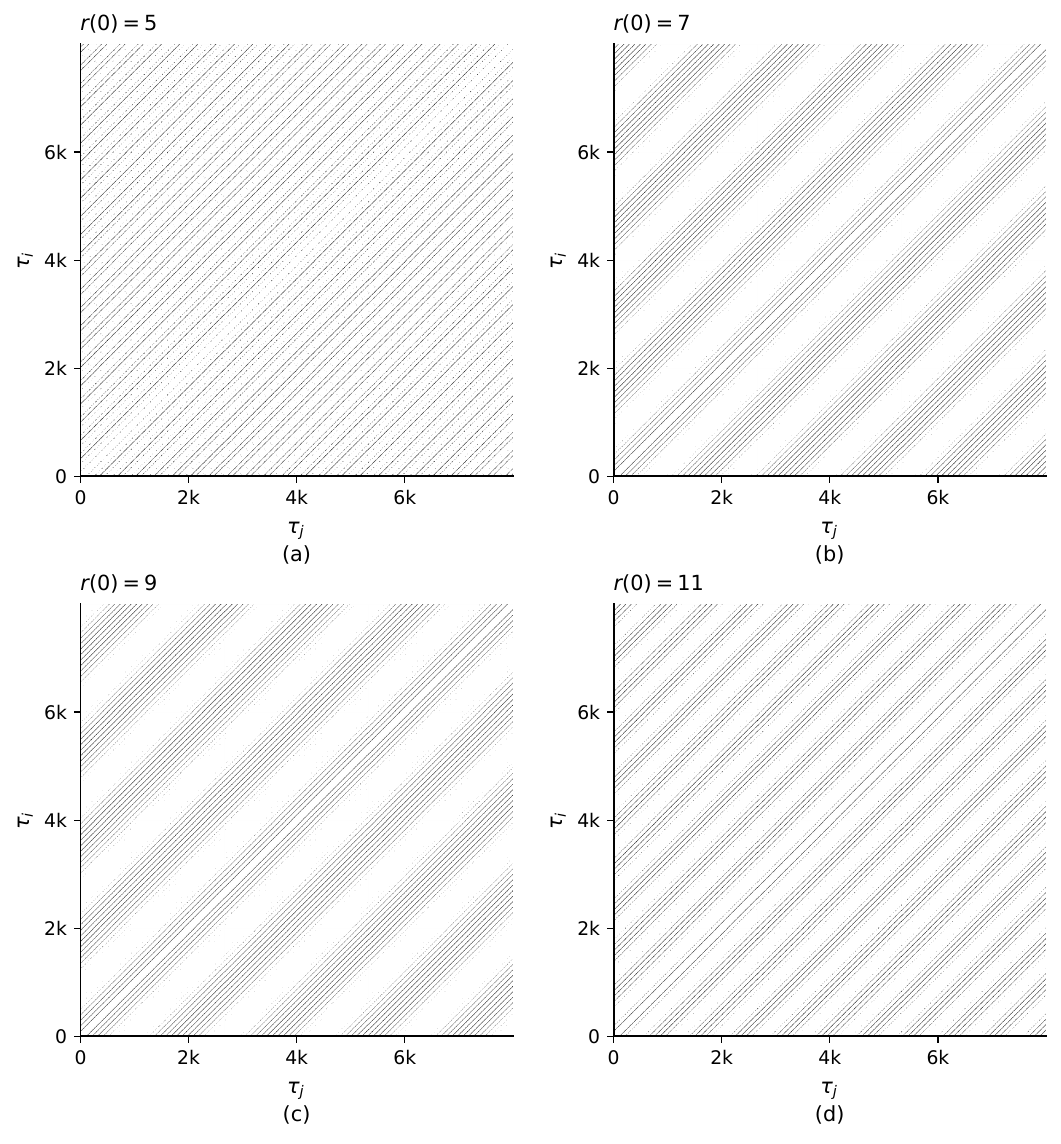}
	\caption{Recurrence plots at $B=0.10$ ($E=1.0004$) for $r(0)=5$, $7$, $9$ and $11$, with the settings of Fig.~\ref{fig:rpB}.}
	\label{fig:rpr0}
\end{figure*}

\begin{figure}
\centering
\includegraphics[width=85mm,height=100mm]{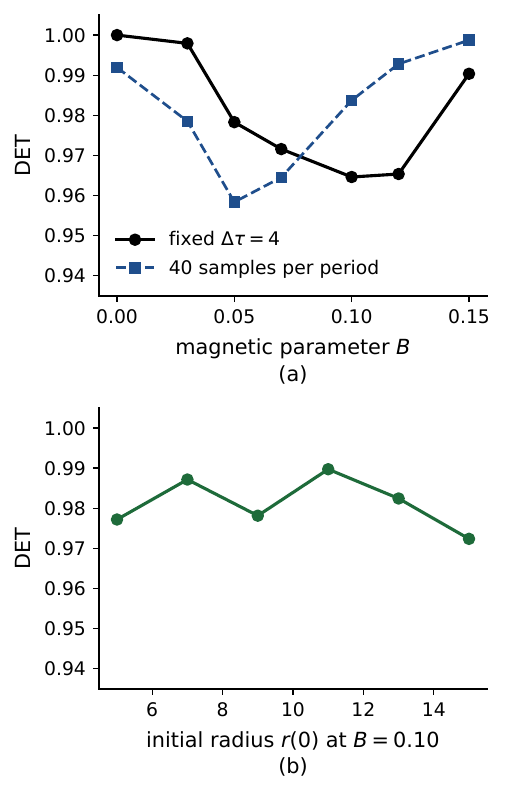}
\caption{DET (a) against $B$ for the $B$ sweep, sampled at fixed $\Delta\tau=4$ (black) and at $40$ points per radial period (blue), and (b) against $r(0)$ at $B=0.10$ ($\Delta\tau=4$). $N=2000$, $\mathrm{RR}=5\%$.}
\label{Fig:DET}
\end{figure}
\begin{figure}
\centering
\includegraphics[width=85mm,height=100mm]{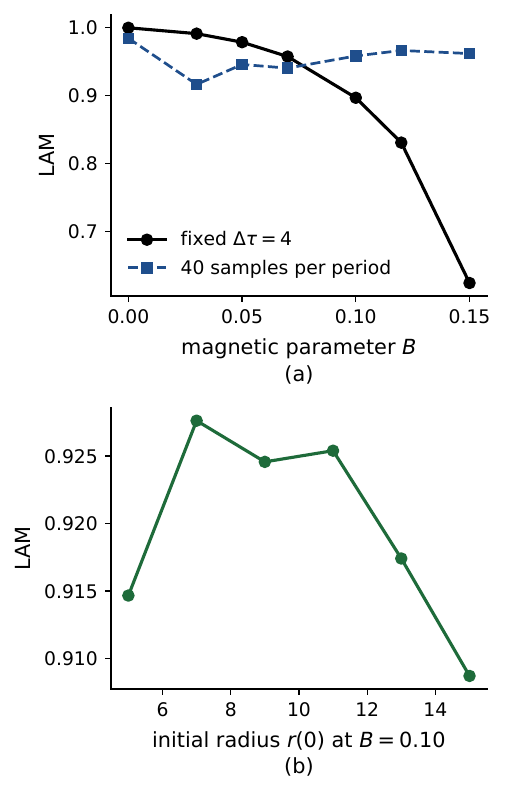}
\caption{LAM against $B$ (a) and $r(0)$ (b); samplings as in Fig.~\ref{Fig:DET}.}
\label{Fig:LAM}
\end{figure}
\begin{figure}
\centering
\includegraphics[width=85mm,height=100mm]{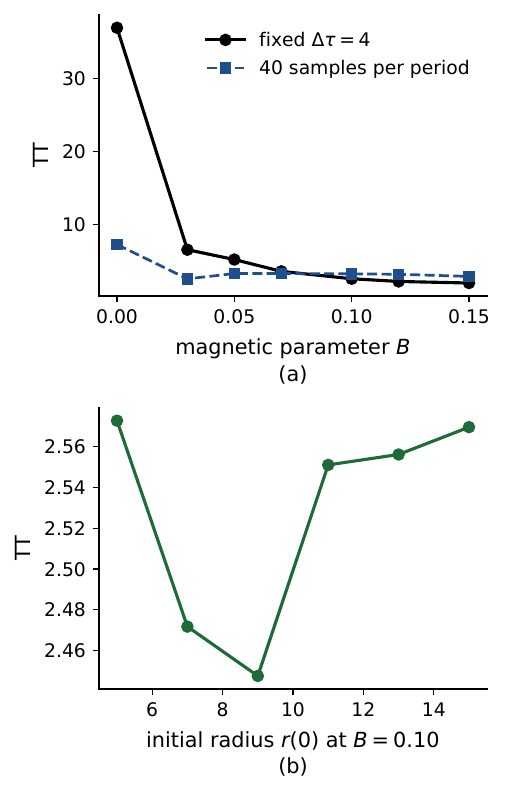}
\caption{TT against $B$ (a) and $r(0)$ (b); samplings as in Fig.~\ref{Fig:DET}.}
\label{Fig:TT}
\end{figure}
\begin{figure}
\centering
\includegraphics[width=85mm,height=100mm]{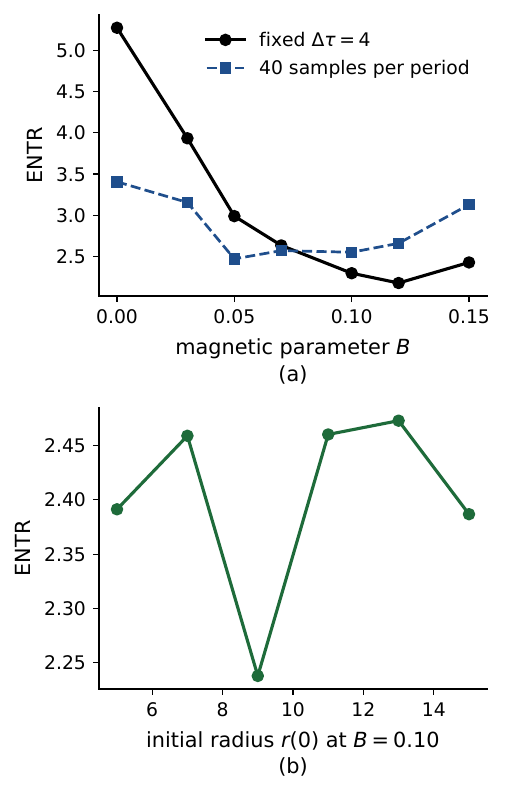}
\caption{Diagonal-line entropy ENTR against $B$ (a) and $r(0)$ (b); samplings as in Fig.~\ref{Fig:DET}.}
\label{Fig:ENTR}
\end{figure}

\begin{figure*}
	\centering
	\includegraphics[width=170mm,height=100mm]{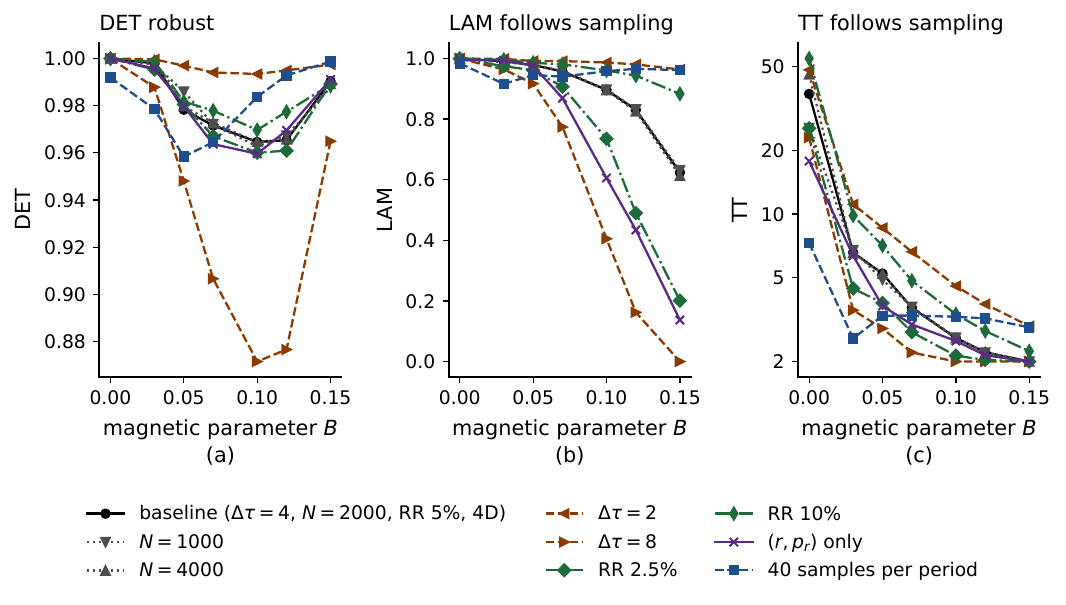}
	\caption{Robustness of DET (a), LAM (b) and TT (c, logarithmic scale) for the orbits of the $B$ sweep. Starting from the baseline ($\Delta\tau=4$, $N=2000$, $\mathrm{RR}=5\%$, standardised four-dimensional state), one setting is changed at a time: $N=1000$ or $4000$; $\Delta\tau=2$ or $8$; $\mathrm{RR}=2.5\%$ or $10\%$; the projection $(r,p_r)$ instead of the full state; and $40$ samples per radial period. Theiler window $5$ and $l_{\min}=v_{\min}=2$ throughout.}
	\label{fig:robust}
\end{figure*}

\subsection{Lyapunov exponents and the Carter constant}
\label{subsec:lyapunov}
Fig.~\ref{fig:lyap}(a) and Table~\ref{tab:RQA} show that all thirteen orbits of the two sweeps behave as regular orbits: their finite-time exponents fall with slopes between $-0.96$ and $-0.72$ and reach $\lambda=4.9\times10^{-5}$ - $6.9\times10^{-5}$ at $\tau=10^5$. This is the same level as the integrable Kerr orbit ($6.9\times10^{-5}$), so no orbit of the sweeps is distinguishable from regular motion over this time.

Integrability is nevertheless broken for $B\neq0$. Fig.~\ref{fig:lyap}(b) shows that the quantity $\mathcal{K}$, conserved to $1.4\times10^{-10}$ at $B=0$, varies along the orbits by $52\%$, $15\%$, $9.5\%$, $4.9\%$, $2.6\%$ and $0.39\%$ of its initial value for $B=0.03$ to $0.15$. The decrease at larger $B$ reflects the smaller latitudinal excursions of these orbits rather than a weaker breaking of separability, since the non-separable part of $\rho^2/\chi$ enters through $\cos^2\theta$.

The fingerprint of broken integrability in phase space is the appearance of resonant island chains. By the Poincar\'e-Birkhoff theorem, a resonant torus of an integrable system breaks up under a non-integrable perturbation into a chain of islands, alternating with unstable fixed points around which thin chaotic layers form, while non-resonant tori survive by the Kolmogorov-Arnold-Moser theorem~\cite{Lichtenberg:1992}. Fig.~\ref{fig:lyap}(c) shows such a chain near $r\simeq30$ at $B=0.05$. Orbits started close to its separatrix, at $r(0)=28.6$ and $29.1$, have much larger finite-time exponents than their neighbours. Such orbits are sticky, alternating between chaotic and nearly regular episodes near the islands, so their finite-time exponent depends on round-off-level details of the start; we therefore integrated five starts for each radius, offset by $0$, $\pm10^{-9}$ and $\pm10^{-6}$. At $\tau=2\times10^5$ the ten exponents range from $2.3\times10^{-4}$ to $1.0\times10^{-3}$ (median $5.2\times10^{-4}$), about $7$ - $35$ times the values of the regular neighbours at $r(0)=29.6$ and $32.1$ ($3.5\times10^{-5}$ and $3.0\times10^{-5}$), which continue to decay. The corresponding Lyapunov times are $10^3$ - $4\times10^3$. In the Kerr section ($B=0$) no island chains appear.



\subsection{Alignment indices}
\label{subsec:sali}
Fig.~\ref{fig:sali}(a) and the last two columns of Table~\ref{tab:RQA} show that SALI stays away from zero for all thirteen orbits of the sweeps: its minimum over $5\times10^4\le\tau\le10^5$ lies between $5.9\times10^{-3}$ and $0.45$, far above the threshold for chaos, and GALI$_2$ ends between $0.057$ and $0.99$. GALI$_3$ and GALI$_4$ decrease as power laws, reaching $1.3\times10^{-6}$ - $3.3\times10^{-4}$ and $7.8\times10^{-12}$ - $2.0\times10^{-8}$ at $\tau=10^5$, with log-log slopes over $10^4\le\tau\le10^5$ between $-0.52$ and $-1.86$ for GALI$_3$ and between $-1.33$ and $-3.67$ for GALI$_4$. These slopes are shallower than the asymptotic values $-2$ and $-4$ of motion on a two-dimensional torus. Even the orbit of the integrable Kerr case, continued to $\tau=4\times10^5$, gives slopes of $-1.82$ and $-2.67$ over $10^5\le\tau\le4\times10^5$ [Fig.~\ref{fig:sali}(b)], so the asymptotic regime is approached slowly for these orbits. The decay is nevertheless algebraic and not exponential. The regular neighbours of the layer at $r(0)=29.6$ and $32.1$ behave in the same way, with SALI minima of $0.011$ and $0.065$.

For the ten starts in the chaotic layer, SALI falls below $10^{-8}$ at $\tau=1.25\times10^4$ for all five starts at $r(0)=28.6$ and at $\tau=2.15\times10^4$ - $3.0\times10^4$ for those at $r(0)=29.1$, and reaches $6\times10^{-16}$ - $1.5\times10^{-12}$ at $\tau=2\times10^5$, while GALI$_3$ and GALI$_4$ fall to $10^{-31}$ - $10^{-27}$ and $10^{-49}$ - $10^{-42}$ [Fig.~\ref{fig:sali}(a), (b)]. The time to reach $10^{-8}$ corresponds to a mean decay rate of SALI of $(0.6$ - $1.5)\times10^{-3}$, of the same order as the LLE of these orbits. SALI and GALI thus separate the layer orbits from their regular neighbours unambiguously within a few times $10^4$.

To estimate how common chaotic orbits are, we computed SALI, with two deviation vectors, to $\tau=10^5$ for $150$ starts with $p_r=0$, evenly spaced over $1\%$ - $99\%$ of the equatorial bound interval, at each of $B=0$, $0.05$, $0.10$ and $0.15$ [Fig.~\ref{fig:sali}(c)]. At $B=0$, $0.10$ and $0.15$ all $150$ starts are regular, with late SALI minima of at least $3.4\times10^{-4}$, $5.1\times10^{-3}$ and $3.7\times10^{-4}$. At $B=0.05$, ten starts are chaotic, all with $r(0)=25.3$ - $29.8$ next to the island chain; two more, at $r(0)=26.8$ and $30.3$, have intermediate SALI minima ($9.6\times10^{-7}$ and $1.2\times10^{-7}$) and an LLE of $1.8\times10^{-4}$ - $1.9\times10^{-4}$, and are left undecided; the remaining $138$ are regular. The LLE at $\tau=10^5$ of the ten chaotic starts is $2.4\times10^{-4}$ - $1.1\times10^{-3}$, against at most $9.5\times10^{-5}$ for the regular ones. A coarser LLE scan at $L=4$, with sixteen starts at each of $B=0.05$, $0.10$ and $0.15$ integrated to $\tau=2\times10^4$, found no orbit with a log-log slope above $-0.5$. On this line of initial conditions, chaotic motion is thus confined to thin layers around resonances at these four field strengths: it occurs for ten of the $150$ starts at $B=0.05$ and for none at the other three. These scans do not sample the weak fields $0<B<0.05$, for which the orbit diagram of Sec.~\ref{subsec:orbitdiagram} finds chaotic windows at the sweep start.



\subsection{Recurrence plots}
\label{subsec:RP}
Figs.~\ref{fig:rpB} and \ref{fig:rpr0} show recurrence plots for the two sweeps. All of them are dominated by long lines parallel to the main diagonal, the pattern of regular quasi-periodic motion: segments of the orbit that come close stay close. For $B=0$ the long radial period (about $395$ samples) produces broad diagonal bands and block-like structures from the slow passages near the turning points. For $B>0$ the radial period spans fewer samples, so the diagonal lines are thinner and more closely spaced, but they remain long; $L_{\max}$ is $614$ samples at $B=0$ and $1687$ - $1979$ for $B\ge0.07$ (Table~\ref{tab:RQA}). The plots for different $r(0)$ at $B=0.10$ are qualitatively alike.

\begin{table*}
\centering
\caption{RQA measures, LLE $\lambda$ (at $\tau=10^5$), relative spread of the Carter-like quantity $\mathcal{K}$ over the sampled orbit, minimum of SALI over $5\times10^4\le\tau\le10^5$ and GALI$_3$ at $\tau=10^5$, for $M=1$, $a=0.4$, $L=3.5$ and $E$ at $90\%$ of the bound-energy window (Table~\ref{tab:protocol}). Upper block: sweep in $B$ with the start at $85\%$ of the equatorial bound interval; lower block: sweep in $r(0)$ at $B=0.10$. RQA on the standardised state $(r,\theta,p_r,p_\theta)$ with $N=2000$, $\Delta\tau=4$, RR fixed at $5\%$, Theiler window 5 and $l_{\min}=v_{\min}=2$; $L_{\max}$ in samples. For reference, the values of the integrable Kerr orbit ($B=0$) set the level of a regular orbit at this integration time.}
\label{tab:RQA}
\renewcommand{\arraystretch}{1.2}
\setlength{\tabcolsep}{3.5pt}
\begin{tabular}{cccccccccccc}
\hline
$B$ & $E$ & $r(0)$ & DET & LAM & TT & $L_{\max}$ & ENTR & $\lambda/10^{-5}$ & $\Delta\mathcal{K}/\mathcal{K}_0$ & SALI$_{\min}$ & GALI$_3$ \\
\hline
0.00 & 0.9873 & 62.62 & 1.000 & 0.999 & 36.98 & 614 & 5.27 & 6.9 & $1.4\times10^{-10}$ & 0.015 & $1.3\times10^{-6}$ \\
0.03 & 0.9886 & 51.30 & 0.998 & 0.991 & 6.56 & 454 & 3.93 & 6.4 & $5.2\times10^{-1}$ & 0.011 & $1.4\times10^{-5}$ \\
0.05 & 0.9904 & 37.86 & 0.978 & 0.978 & 5.22 & 742 & 2.99 & 5.7 & $1.5\times10^{-1}$ & 0.0068 & $5.1\times10^{-5}$ \\
0.07 & 0.9935 & 27.20 & 0.972 & 0.957 & 3.60 & 1687 & 2.63 & 5.2 & $9.5\times10^{-2}$ & 0.24 & $3.3\times10^{-5}$ \\
0.10 & 1.0004 & 16.77 & 0.965 & 0.896 & 2.58 & 1942 & 2.30 & 5.9 & $4.9\times10^{-2}$ & 0.15 & $4.2\times10^{-5}$ \\
0.12 & 1.0062 & 12.13 & 0.965 & 0.830 & 2.21 & 1952 & 2.18 & 6.3 & $2.6\times10^{-2}$ & 0.086 & $2.5\times10^{-5}$ \\
0.15 & 1.0177 & 7.45 & 0.990 & 0.624 & 2.00 & 1979 & 2.43 & 5.1 & $3.9\times10^{-3}$ & 0.0059 & $3.3\times10^{-4}$ \\
\hline
0.10 & 1.0004 & 5.00 & 0.977 & 0.915 & 2.57 & 1916 & 2.39 & 5.8 & $9.4\times10^{-2}$ & 0.12 & $1.3\times10^{-5}$ \\
0.10 & 1.0004 & 7.00 & 0.987 & 0.928 & 2.47 & 1975 & 2.46 & 6.5 & $1.1\times10^{-1}$ & 0.047 & $2.7\times10^{-5}$ \\
0.10 & 1.0004 & 9.00 & 0.978 & 0.925 & 2.45 & 1975 & 2.24 & 6.0 & $9.8\times10^{-2}$ & 0.024 & $5.2\times10^{-5}$ \\
0.10 & 1.0004 & 11.00 & 0.990 & 0.925 & 2.55 & 1975 & 2.46 & 4.9 & $1.1\times10^{-1}$ & 0.45 & $3.0\times10^{-4}$ \\
0.10 & 1.0004 & 13.00 & 0.982 & 0.917 & 2.56 & 1890 & 2.47 & 6.4 & $1.0\times10^{-1}$ & 0.24 & $3.6\times10^{-5}$ \\
0.10 & 1.0004 & 15.00 & 0.972 & 0.909 & 2.57 & 1916 & 2.39 & 6.3 & $7.8\times10^{-2}$ & 0.046 & $2.2\times10^{-5}$ \\
\hline
\end{tabular}
\end{table*}

\subsection{Recurrence quantification measures}
\label{subsec:RQA}

Table~\ref{tab:RQA} and Figs.~\ref{Fig:DET}-\ref{Fig:ENTR} give the RQA measures. RR is fixed at $5\%$ by construction and is not shown.

\textit{\textbf{Determinism:}} DET stays between $0.965$ and $1.000$ for all field strengths (Fig.~\ref{Fig:DET}), with a shallow minimum at $B=0.10$ - $0.12$ at fixed $\Delta\tau$. When the orbits are sampled at $40$ points per radial period, DET ranges from $0.958$ to $0.999$ with its minimum at $B=0.05$ instead. Neither sampling shows a systematic decrease with $B$, and the values are those of strongly deterministic, regular dynamics.

\textit{\textbf{Laminarity and trapping time:}} At fixed $\Delta\tau$, LAM falls from $0.999$ at $B=0$ to $0.624$ at $B=0.15$, and TT from $36.98$ to $2.00$ (Figs.~\ref{Fig:LAM} and \ref{Fig:TT}). This trend should not be read as a loss of regularity. Over the same range the number of samples per radial period falls from $395$ to $20$, and vertical lines, which record slow passages, shorten accordingly. At $40$ points per radial period LAM stays between $0.916$ and $0.984$ and TT between $2.57$ and $3.30$ for $B>0$ ($7.28$ at $B=0$), with no trend in $B$. The decrease of LAM and TT at fixed $\Delta\tau$ is therefore a consequence of sampling a shorter period with the same step, not of the dynamics.

\textit{\textbf{Diagonal-line Entropy:}} ENTR decreases from $5.27$ at $B=0$ to $2.18$ at $B=0.12$ at fixed $\Delta\tau$ and lies between $2.47$ and $3.41$ at $40$ points per period (Fig.~\ref{Fig:ENTR}). The higher value for $B=0$ comes from the broad range of line lengths produced by the long radial period.

\textit{\textbf{Dependence on the initial radius:}} At $B=0.10$ the six starting radii give DET $=0.972$ - $0.990$, LAM $=0.909$ - $0.928$, TT $=2.45$ - $2.57$ and ENTR $=2.24$ - $2.47$, with no systematic dependence on $r(0)$ (panels b of Figs.~\ref{Fig:DET}-\ref{Fig:ENTR}), consistent with their regular Lyapunov exponents ($4.9\times10^{-5}$ - $6.5\times10^{-5}$).

\textit{\textbf{Can RQA detect the chaotic layer?}} We applied the same analysis to the two chaotic-layer orbits at $B=0.05$ and to two regular neighbours, for four samplings ($\Delta\tau=4$ with $N=2000$ and $4000$; $10$ and $40$ points per radial period with $N=2000$). LAM differs by at most $0.01$ between chaotic and regular orbits in every sampling, and DET by at most $0.01$ in three of them; at $\Delta\tau=4$, $N=2000$, for example, DET $=0.988$ and $0.986$ for the layer orbits and $0.985$ and $0.986$ for the regular ones. At $10$ points per period DET is even up to $0.04$ \emph{higher} for one layer orbit than for the regular ones. $L_{\max}$, in contrast, is shorter for the layer orbits in three of the four samplings, by factors between $1.6$ and $12$: $1230$ and $1681$ against $2750$ and $2977$ at $N=4000$, $426$ and $779$ against $1499$ and $1880$ at $40$ points per period, and $163$ and $436$ against $1098$ and $1970$ at $10$ points per period. At $\Delta\tau=4$, $N=2000$ the two groups overlap ($475$ and $1468$ against $1217$ and $977$). Of the measures considered, $L_{\max}$ is therefore the one sensitive to weak chaos with Lyapunov times of order $10^3$, provided the record spans many Lyapunov times.


\section{Robustness of RQA}\label{sec:sensitivity}
The RQA measures depend on choices that do not enter the dynamics: the sampling step, the length of the record, the recurrence threshold and the state vector. To separate their influence from that of $B$, we recomputed the measures for the $B$ sweep with one setting changed at a time (Fig.~\ref{fig:robust}).

DET is robust. Over all nine settings and seven field strengths it lies between $0.871$ and $1.000$, and only doubling the sampling step lowers it appreciably (to $0.871$ at $B=0.10$); no setting produces a systematic decrease with $B$. The length of the record has little effect on any measure: halving or doubling $N$ at fixed $\Delta\tau$ changes LAM at $B=0.15$ only between $0.613$ and $0.631$.

LAM and TT, in contrast, are controlled by the sampling and the threshold. At $B=0.15$, LAM is $0.964$ for $\Delta\tau=2$, $0.624$ for the baseline and $0.000$ for $\Delta\tau=8$; it is $0.201$ for $\mathrm{RR}=2.5\%$ and $0.883$ for $\mathrm{RR}=10\%$, and $0.137$ for the projection $(r,p_r)$. TT at $B=0$ ranges from $7.3$ to $54.4$ across the settings. With $40$ samples per radial period both measures are nearly flat for $B>0$. The decrease of LAM and TT with $B$ at fixed $\Delta\tau$ (Sec.~\ref{subsec:RQA}) is therefore a statement about how many samples fall within a radial period, which decreases from $395$ to $20$ as the bound region shrinks, and not about the regularity of the motion. In particular, a vanishing LAM or a TT at its lower bound $v_{\min}$ cannot by itself be taken as evidence of chaos. We conclude that, for orbits whose characteristic period varies with the parameters, RQA measures should be compared at a fixed number of samples per period and with a fixed recurrence rate, and that any interpretation in terms of chaos should be checked against Lyapunov exponents, alignment indices or Poincar\'e sections.

\section{Conclusion}
\label{sec:conclusion}
We have studied the motion of electrically neutral massive particles on bound orbits around the rotating KBR BH, combining RQA with the largest Lyapunov exponent, the SALI and GALI alignment indices and Poincar\'e sections. The KBR spacetime offers a clean test of whether a magnetic field can break integrability through the geometry alone: in the Kerr limit the motion is integrable, and for $B\neq0$ the conformal factor $1/\chi$ makes the mass term $\rho^2/\chi$ non-separable, so that the Carter constant is lost. Null geodesics, for which this term is absent, remain separable.

For $a=0.4$, $L=3.5$, $B\le0.15$ and energies at $90\%$ of the bound-energy window, our first finding concerns the bound motion itself. The window of bound energies moves upward with $B$, and energies above unity can be bound, so that orbits at different $B$ must be compared at a fixed relative energy rather than at a fixed $E$.

The bifurcation analysis of equatorial circular orbits explains this window. Stable and unstable circular orbits are born together in a saddle-centre bifurcation at the ISCO, with the square-root separation of the two branches that characterises a fold. The magnetic field raises the angular momentum of the fold from $3.034$ at $B=0$ to $3.392$ at $B=0.15$, while the ISCO radius grows only from $4.614$ to $4.727$, in agreement with the closed form of Ref.~\cite{Wang:2025isco}. The bound-energy window at $L=3.5$ is the gap between the stable and the unstable circular-orbit energies, and it narrows with $B$ because $L_{\rm ISCO}$ approaches $L=3.5$. Unlike in the Kerr case, the stable branch ends at an outer circular photon orbit, at $r\simeq412$, $104$ and $46$ for $B=0.05$, $0.10$ and $0.15$, far outside the bound orbits studied here.

Integrability is broken for every $B\neq0$: the Carter-like quantity, conserved to $10^{-10}$ in the Kerr limit, varies by up to $52\%$ along the orbits. This broken integrability does not, however, translate into widespread chaos. All orbits of the two parameter sweeps have finite-time Lyapunov exponents at the level of the integrable Kerr orbit, and the Poincar\'e sections are dominated by invariant tori. Chaos appears in thin layers around resonant island chains, such as the chain near $r\simeq30$ at $B=0.05$, where the finite-time exponent reaches $2\times10^{-4}$ - $1\times10^{-3}$. The orbit diagram over $151$ field strengths qualifies this picture at weak fields: the starting point of the sweeps is chaotic in narrow windows between $B=0.002$ and $0.027$, where the bound orbits are largest, with LLE estimates of $1.8\times10^{-4}$ - $1.2\times10^{-3}$, whereas it is regular for every field strength from $B=0.028$ to $0.15$, including all values of the main sweep.

The alignment indices give the same verdict independently of the LLE. For all thirteen orbits of the sweeps SALI stays above $5\times10^{-3}$, and GALI$_3$ and GALI$_4$ decrease as power laws, as expected on invariant tori, although more slowly than their asymptotic laws over the times considered. For the starts in the chaotic layer, SALI falls below $10^{-8}$ within $\tau=3\times10^4$. Scans of $150$ starting radii per field strength find chaotic orbits only at $B=0.05$, ten in all, in a narrow band of radii next to the island chain, consistent with a chaotic component of small extent at these field strengths.

The recurrence analysis is consistent with this picture. DET stays above $0.95$ for all field strengths. The decrease of LAM and TT with $B$ at a fixed sampling step disappears at a fixed number of samples per radial period and is a sampling effect. DET and LAM do not distinguish the chaotic-layer orbits from regular ones, whereas $L_{\max}$ is shorter for them in three of four samplings.

These results show that, in this parameter range, the magnetic field of the KBR solution changes the structure of phase space, visibly through island chains, while leaving most bound orbits regular. Since orbital frequencies remain well defined for most bound orbits, frequency-based modelling of orbits in the KBR spacetime, such as for extreme mass-ratio inspirals~\cite{Li:2026kbr}, is not undermined by chaos for most of these field strengths, although the weak-field windows of the orbit diagram show that large orbits near the upper edge of the energy window can be chaotic. The island chains themselves are of potential observational interest: in other non-Kerr spacetimes, the passage of an inspiral through a Birkhoff chain produces a plateau in the ratio of orbital frequencies that has been proposed as a gravitational-wave signature of broken integrability~\cite{Apostolatos:2009}. The width of the KBR chains and their effect on inspirals remain to be quantified. On the methodological side, our results caution that RQA trends, in particular of LAM and TT, can reflect the sampling rather than the dynamics, and that weak chaos with Lyapunov times of order $10^3$ can leave DET and LAM unchanged.

The present study covers a single spin, one axial angular momentum and one relative energy, it samples one orbit per field strength in the main sweep, and its bifurcation analysis is restricted to prograde equatorial circular orbits. Larger spins and field strengths, other angular momenta and energies, and ensemble estimates of the chaotic phase-space fraction, as well as charged particles coupled to the KBR electromagnetic field, are natural extensions.

\bibliographystyle{apsrev4-1}
\bibliography{reference}

\end{document}